\documentclass[aps,prl,reprint,superscriptaddress,amsmath,amssymb,floatfix]{revtex4-2}

\usepackage{graphicx}
\usepackage{dcolumn}
\usepackage{bm}
\usepackage[normalem]{ulem}

\usepackage{xcolor}
\usepackage{xr-hyper}
\usepackage{hyperref}
\hypersetup{
    colorlinks=true,
    linkcolor=blue,
    citecolor=blue,
    urlcolor=blue
}
\usepackage{cleveref}
\crefname{figure}{Fig.}{Figs.}
\Crefname{figure}{Fig.}{Figs.}

\makeatletter
\renewcommand{\section}{
  \@startsection
    {section}
    {1}
    {\z@}
    {0.8cm \@plus 1ex \@minus .2ex}
    {-.3333em}
    {\normalfont\normalsize\itshape}
}

\def\@runin@to@section#1#2#3{#1#2#3.\textemdash}
\def\@runin@tos@section#1#2{#1#2.\textemdash}

\makeatother

\begin{document}

\preprint{APS/123-QED}

\title{Spin waves, spin-lattice coupling and chirality in altermagnetic MnTe}

\author{Garima}
\email{garima.garima@tu-dresden.de}
\affiliation{Institut f\"ur Festk\"orper- und Materialphysik, Technische Universit\"at Dresden, 01062 Dresden, Germany}

\author{Thomas P. Devereaux}
\affiliation{Stanford Institute for Materials and Energy Sciences,
SLAC National Accelerator Laboratory, 2575 Sand Hill Road, Menlo Park, CA 94025, USA}
\affiliation{
Department of Materials Science and Engineering, Stanford University, Stanford, CA 94305, USA}
\affiliation{
Geballe Laboratory for Advanced Materials, Stanford University, Stanford, CA 94305, USA}

\author{Rudi Hackl}
\affiliation{Leibniz Institute for Solid State and Materials Research Dresden (IFW-Dresden), Helmholtzstr. 20, 01069 Dresden, Germany}
\affiliation{School of Natural Sciences, Department of Physics E51, Technical University Munich, 85748 Garching, Germany}

\author{Daniel Jost}
\affiliation{Stanford Institute for Materials and Energy Sciences, SLAC National Accelerator Laboratory, 2575 Sand Hill Road, Menlo Park, CA 94025, USA}
\affiliation{Linac Coherent Light Source, SLAC National Accelerator Laboratory, Menlo Park, CA, USA}

\author{Sonia Deswal}
\affiliation{Leibniz Institute for Solid State and Materials Research Dresden (IFW-Dresden), Helmholtzstr. 20, 01069 Dresden, Germany}

\author{Myrsini Kaitatzi}
\affiliation{Leibniz Institute for Solid State and Materials Research Dresden (IFW-Dresden), Helmholtzstr. 20, 01069 Dresden, Germany}

\author{Eder G. Lomeli}
\affiliation{Advanced Light Source, Lawrence Berkeley National Laboratory, Berkeley, CA, USA}

\author{Kl\'ara Uhl\'i\v{r}ov\'a}
\affiliation{Department of Condensed Matter Physics, Faculty of Mathematics and Physics, Charles University, Ke Karlovu 5, Prague CZ-12116, Czechia}

\author{Helena Reichlov\'a}
\affiliation{Institute of Physics, Czech Academy of Sciences, Prague, Czechia}

\author{Jochen Geck}
\affiliation{Institut f\"ur Festk\"orper- und Materialphysik, Technische Universit\"at Dresden, 01062 Dresden, Germany}
\affiliation{W\"urzburg–Dresden Cluster of Excellence ctd.qmat, Technische Universit\"at Dresden, 01062 Dresden, Germany}

\author{Bernd Büchner}
\affiliation{Leibniz Institute for Solid State and Materials Research Dresden (IFW-Dresden), Helmholtzstr. 20, 01069 Dresden, Germany}
\affiliation{W\"urzburg–Dresden Cluster of Excellence ctd.qmat, Technische Universit\"at Dresden, 01062 Dresden, Germany}

\author{Thomas U. B\"ohm}
\email{t.boehm@ifw-dresden.de}
\affiliation{Leibniz Institute for Solid State and Materials Research Dresden (IFW-Dresden), Helmholtzstr. 20, 01069 Dresden, Germany}

\date{\today}
\begin{abstract}
Altermagnetic $\alpha$-MnTe is studied by polarization-resolved Raman scattering experiments in the temperature range 15 to 330~K. We observe magnon and coupled magnon-phonon excitations in the N\'eel state below $T_{\mathrm N}=307$~K. The two-magnon excitations are readily explained by spin-wave theory. The weak anti-symmetric ($A_{2g}$) component on top of the two-magnon response indicates chiral excitations. The coupling between magnons and phonons having opposite momenta activates an additional excitation appearing below $T_{\mathrm N}$. It is explained in terms of single-ion anisotropy being modulated by lattice vibrations.
\end{abstract}

\maketitle

\section{\label{introduction}Introduction}
Altermagnetism has recently been identified as a new class of magnetic order \cite{smejkal2022, smejkal2022a, mazin2022} and quickly attracted significant interest from both a fundamental physics and applications-oriented perspective \cite{bose2022, yang2020, HUSSAIN2025, yang2021chiral}. Key properties, such as the anomalous Hall effect, spin dependent splitting of the electron bands \cite{osumi2024} or nondegenerate magnon dispersions of opposite chirality \cite{liu2024, kravchuk2025}, do not result from spin-orbit (SO) coupling but from the underlying crystal structure or symmetry and may thus be realized in systems with light elements having nearly negligible SO interactions.

Although antiferromagnetic order in hexagonal MnTe has been known since 1939 \cite{squire1939}, the splitting of the electronic bands expected away from the high-symmetry directions was observed only recently by angle-resolved photoemission spectroscopy below the N\'eel temperature $T_{\rm N}=307~\mathrm{K}$ and found to be as large as 0.8~eV \cite{krempasky2024,osumi2024}. A related momentum-dependent splitting of the magnon dispersion was demonstrated by inelastic neutron scattering. Calculations show that this $2\,\mathrm{meV}$ splitting in the middle of the $\Gamma-L$ direction is associated with long-range exchange interactions between Mn moments \cite{liu2024,liu2_2026}. Resonant inelastic X-ray scattering revealed circular dichroism of the magnons along the the $\Gamma-L$ line, consistent with the predicted $g$-wave pattern of magnon chirality \cite{jost2025}.

Since altermagnetism has a structural rather than a magnetic origin \cite{roig2024}, the role of the lattice and its interaction with spin order is a central question. Addressing this issue opens a path toward future applications in spintronics as magnons couple to electromagnetic stimuli only in the GHz range while phonons have typically THz energies. The THz range became accessible, if substantial magnon-phonon coupling would exist. A second question is whether altermagnetism and its consequences and signatures such as chirality or band splitting can be pinned down in tabletop experiments.

Inelastic (Raman) scattering of light offers access to both spin and lattice excitations and their interactions and, thus, is a highly valuable tool here \cite{economou1976, liu2021}. Yet, the lattice excitations are currently not well understood \cite{cui2026,zhang2020,demelo1991,wu2026,fred1985,uykur2026}, and there are neither results on the imprint of the spin excitations on the Raman spectra nor on the potentially relevant \cite{liu2021} spin-phonon interactions. The magnetic excitation in a system with at least five noncollinear exchange interactions $J_i$ \cite{liu2024} call for a thorough light scattering study using in- and out-of-plane photon polarizations \cite{fleuryloudon}, as illustrated in Fig.~\ref{fig1}, in particular for scrutinizing long-range exchange and chiral excitations.

In this Letter, we present the results of these studies and find clear evidence that spin and lattice are intertwined. The appearance of a mode popping up unexpectedly below $T_{\rm N}$ between the two-phonon and the two-magnon range is traced back to magnon-phonon coupling in the presence of single-ion orbital anisotropy in the phonon field. The signal isolated in the chiral $A_{2g}$ channel is symmetry-compatible with weak ferromagnetism on top of the altermagnetic order.

\section{Experiments}$\alpha$-MnTe, as illustrated in Fig.~\ref{fig1}, was grown using a Bridgman-type method. Details are described in the Supplementary Material (SM) \cite{supplement}. The Raman experiments were performed on the $a\text{-}b^\ast$ and $b^\ast\text{-}c$ surfaces (see Fig.~\ref{fig1}) thus allowing the projection of all $J_i$'s. For excitation predominantly the green line at 532\,nm of a single-line solid state laser was used. The light was focused to a spot of $50\times120~\mu$m at an angle of incidence of $68^{\rm o}$. The scattering geometries of the Raman experiment are described using Porto notation, ${\bf k}_{i}({\bf e}_{i} {\bf e}_{s}){\bf k}_{s}$, where ${\bf k}_{i}$ and ${\bf k}_{s}$ denote the propagation directions of the incident and scattered light, respectively, and ${\bf e}_{i}$ and ${\bf e}_{s}$ the polarization vectors. For example, $c(ab^\ast)\bar{c}$ denotes back-scattering along the $c$ axis with the incident light polarized along $a$ and the scattered light analyzed along $b^\ast$. Right- and left-circular polarizations, denoted by $r$ and $l$, are defined as $({\bf e}_a\pm i{\bf e}_{b^\ast})/\sqrt{2}$ and are used only for measurements on the $a\text{-}b^\ast$ plane.
\begin{figure}
\centering
\includegraphics{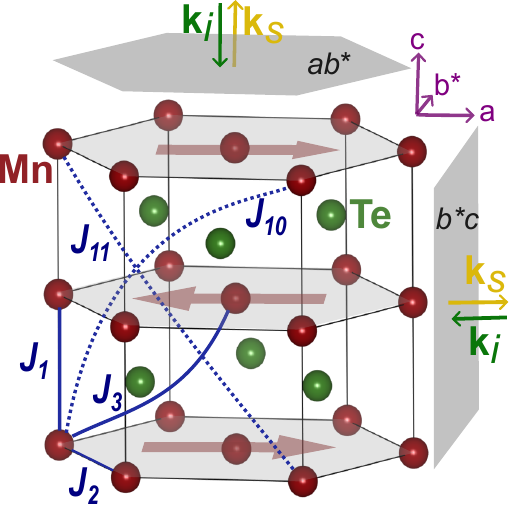}
\caption{\textbf{Structure and exchange interaction in MnTe.} Crystal structure of $\alpha$-MnTe and axes in the Cartesian system ($a,b^\ast,c$), where $b^\ast$ denotes the lattice direction in the basal plane perpendicular to $a$. The crystal has hexagonal Mn planes (light grey areas) with a Mn atom also in the center. Dominant exchange interactions $J_1, J_2, J_3$ are indicated as solid, $J_{10}$, and $J_{11}$ as dashed blue lines, yielding the depicted magnetic structure: magnetic $\tfrac{5}{2}$-moments at each Mn-site align ferromagnetically within the hexagonal planes (red arrows) and antiferromagnetically out-of-plane. Here, the N\'eel vector axis is parallel to $a$. In general, its alignment with an axis rotated by 120 and 240$^\circ$ around $c$ are degenerate. Grey-shaded hexagonal $a\text{-}b^\ast$ plane (top) and the rectangular $b^\ast\text{-}c$ plane (right) areas show the surface planes, where Raman experiments were performed on. The applied linear and circular polarizations lie within these planes. The wave-vectors $\bf{k}_\mathrm{i}$ and $\bf{k}_\mathrm{s}$ describe the incident and scattered light directions, respectively.}
\label{fig1}
\end{figure}
\section{Results}
\begin{figure}
\centering
\includegraphics{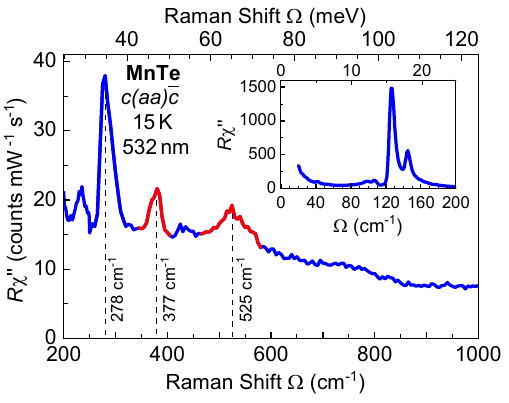}
\caption{\textbf{Characteristic Raman spectrum of MnTe at 15~K.} We focus on the spectral range between 200 and 1000~cm$^{-1}$ and the features which appear exclusively in the altermagnetic state, at 377~cm$^{-1}$ and in the range between 460 and 585~cm$^{-1}$, as highlighted in red. Inset: Low-energy spectral range displaying two weak phonons followed by two very strong phonon modes.} 
\label{fig2}
\end{figure}

Figure \ref{fig2} shows a Raman spectrum measured on the $a\text{-}b^\ast$ plane ($c(aa)\bar{c}$) at 15~K. The spectrum exhibits a continuum with an intensity on the order of 10--20~counts~mW\(^{-1}\)~s\(^{-1}\). At frequencies up to 278~cm\(^{-1}\), narrow peaks are superimposed on this continuum, with the strongest line reaching a peak intensity of 1500~counts~mW\(^{-1}\)~s\(^{-1}\) (inset). These peaks are present above and below $T_{\rm N}$, supporting their assignment as lattice vibrations. In contrast, the two features at 377~cm\(^{-1}\) and in the range 460--585~cm\(^{-1}\) (highlighted in red in Fig.~\ref{fig2}), are weaker by more than two orders of magnitude. Both features appear only below $T_{\rm N}$ and are thus related to magnetism.\\ 

Below 200~cm$^{-1}$, four phonon modes can be resolved (inset in Fig.~\ref{fig2}) with the strongest two modes appearing between 110 and 150~cm$^{-1}$. The energies of these peaks are consistent with earlier Raman experiments \cite{cui2026,wu2026,uykur2026,ren2026}. However, their origin remains elusive since group theory and density functional theory (DFT) predict only one $E_{2g}$ phonon \cite{rousseau1981, mu2019, thapa2026}. Above the phonon range (see Fig.~\ref{figS7} of SM), we observe a line at 278~cm$^{-1}$ originating from two phonon scattering 
in agreement with previous studies \cite{wu2026}. The peak at 278~cm$^{-1}$ lies at twice the energy of the strongest infrared-active phonon at 17.2~meV (139~cm$^{-1}$) \cite{kimura2026a}, and provides a natural candidate for the observed two-phonon feature. Although the individual $A_{2u}$ phonon is forbidden in first-order Raman scattering, its overtone is Raman active because $A_{2u}\otimes A_{2u}=A_{1g}$ \cite{hayes2012, Overtone_mode}. In general, two-phonon scattering probes phonon pairs with opposite momenta throughout the Brillouin zone (BZ). Weakly dispersive phonon branches give rise to narrow spectral features, whereas dispersive branches contribute as a broad and hence unresolvable continuum.\\

\begin{figure}
\centering
\includegraphics{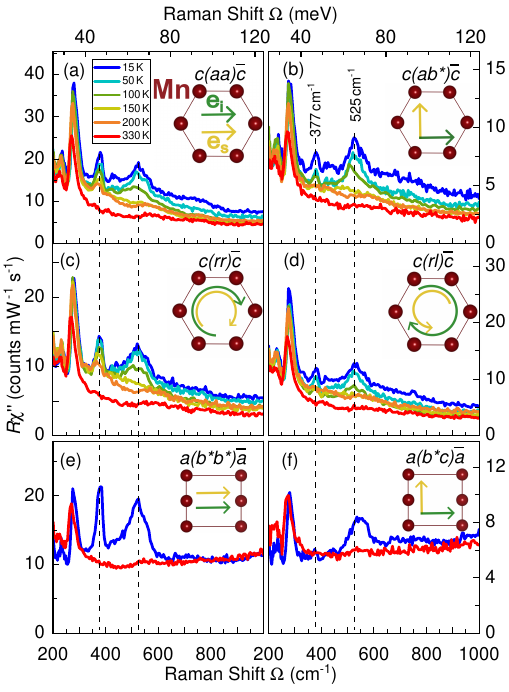}
\caption{\textbf{Polarization and temperature dependence of the Raman spectra of MnTe in the range 200-1000~cm$^{-1}$ and 15-330~K.} (a)-(d) Spectra taken from the $a\text{-}b^\ast$ plane. The variation with polarization of the intensities of the three main peaks is small. The peaks at 230 and 280~cm$^{-1}$ appear at all temperatures and polarizations. The line at 377~cm$^{-1}$ is present for $T\leq$200~K. The broad maximum between 460-585~cm$^{-1}$ is clearly observable below 100~K. (e) and (f) Spectra taken from the $b^\ast\text{-}c$ plane. (e) For $a(b^\ast b^\ast)\bar{a}$, the peak at 377~cm$^{-1}$, marked by a vertical dashed line, is much stronger than the maximum at 525~cm$^{-1}$ and stronger than in all configurations in the $a\text{-}b^\ast$ plane. (f) For $a(b^\ast c)\bar{a}$ polarization, the line at 377~cm$^{-1}$ almost vanishes. The broad maximum peaks at 545~cm$^{-1}$ rather than 525~cm$^{-1}$ as in all other polarizations (see vertical dashed line at 525~cm$^{-1}$).}
\label{fig3}
\end{figure}
\begin{figure}
    \centering
    \includegraphics{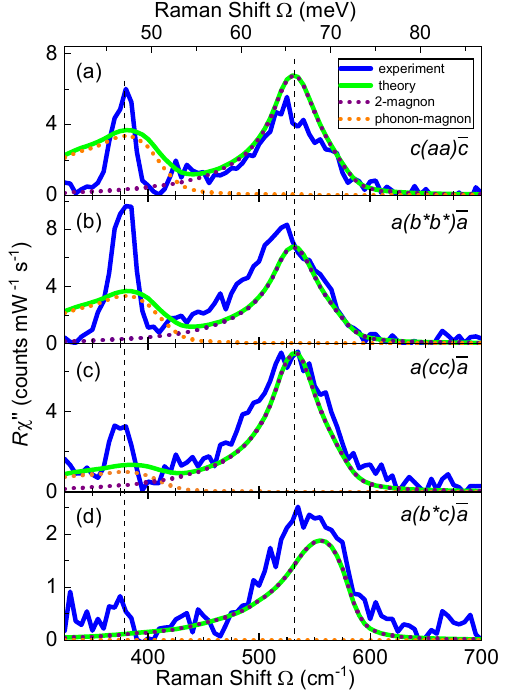}
    \caption{\textbf{Comparison between experimental Raman spectra at 15~K with calculated spectra.} A linear background was subtracted from the experimental data as shown in Fig.~\ref{fig3}~(a), (e), and (f), respectively. Contribution from the two-magnon (dotted purple) and phonon-assisted one-magnon (dotted orange) responses yield the total theoretically obtained spectra (solid light green). The calculated spectra were fitted simultaneously to the experimental data using common intensity prefactors for the phonon–magnon and two-magnon contributions and a relative Raman coupling coefficient for the interplane exchange pathway $J_1$. Details of the fitting procedure are provided in the SM \cite{supplement}.}
    \label{fig4}
\end{figure}
\begin{figure}
    \centering
    \includegraphics{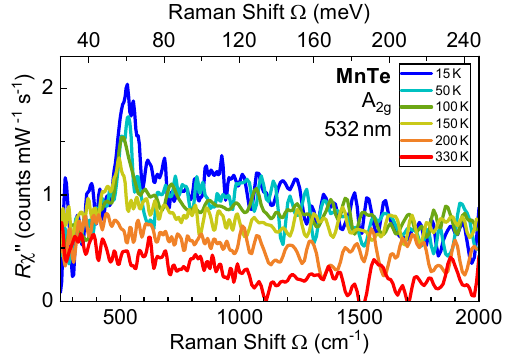}
    \caption{\textbf{Temperature dependence of the $A_{2g}$ response.} The $A_{2g}$ spectra cannot directly be measured but are the result of a linear combination of the spectra obtained from the $a\text{-}b^\ast$ plane [see Fig. \ref{fig3} (a)-(d)]. }
    \label{fig5}
\end{figure}
We now focus on the magnetic excitation at 460--585~cm$^{-1}$. Figure~\ref{fig3} shows its temperature and polarization dependence in the $a\text{-}b^\ast$ and $b^\ast\text{-}c$ planes. Scattering from the latter plane accesses polarizations along the $c$-axis, the direction of the dominant antiferromagnetic Mn-Mn exchange $J_1=3.99$~meV \cite{liu2024}, perpendicular to the magnetic easy plane. The excitation is observed at and below 100~K in all measured polarization configurations on both planes and depends weakly on the excitation wavelength (457--561~nm, Fig.~\ref{figS3}). It is centered near 525~cm$^{-1}$, except for $a(b^\ast c)\bar{a}$, where it shifts to higher frequencies by approximately 20~cm$^{-1}$. To identify its microscopic origin, we calculate the polarization-dependent Raman response using linear spin-wave theory based on the three-dimensional magnon dispersion measured by inelastic neutron scattering~\cite{liu2024}.

The magnon dispersion exhibits two nearly flat regions at the BZ boundaries, near the face center ($M$, 33~meV) and the edges ($L$, 35~meV), both giving rise to an enhanced magnon density of states \cite{liu2024}. Two-magnon Raman scattering simultaneously excites magnons with opposite momenta $\mathbf{q}_\mathrm{m}$ and $-\mathbf{q}_\mathrm{m}$. Given the large Mn spin ($S=5/2$), we employ linear spin-wave theory \cite{yumnam2024} to calculate the polarization-resolved Raman spectra within the nonresonant Fleury--Loudon formalism \cite{fleuryloudon}. The Heisenberg Hamiltonian of Ref.~\cite{liu2024} includes single-ion anisotropy and exchange interactions $J_1$, $J_2$, $J_3$, and the long-range couplings $J_{10}$ and $J_{11}$ (Fig.~\ref{fig1}). The calculated spectra reproduce the experimental peak energies and their polarization dependence (Fig.~\ref{fig4}). Different polarization configurations project distinct regions of the magnon dispersion and account for the shift of the maximum to 545~cm$^{-1}$ in $a(b^\ast c)\bar{a}$ polarization away from 525~cm$^{-1}$ in all other spectra.

For accessing possible chiral excitations in the presence of time-reversal symmetry breaking, we extract all symmetries from the measured spectra. In addition to the $A_{1g}$ and $E_{2g}$ channels Raman active in the $P6_3/mmc$ space group, we obtain also the antisymmetric $A_{2g}$ channel. It is not visible as an isolated line in the data but can be extracted as
\begin{equation}
I_{A_{2g}}=
\frac12(I_{ab^*}-I_{aa})
+\frac14(I_{rr}+I_{ll}),
\end{equation}
where $I_{\alpha\beta}$ denotes the intensity in the respective polarization configuration \cite{chelwani2018,supplement}. The resulting $A_{2g}$ peak at 525~cm$^{-1}$ is displayed in Fig.~\ref{fig5} and visible for temperatures at and below 150~K with an intensity of smaller than 1~count~mW$^{-1}$~s$^{-1}$, nearly independent of the excitation wavelength (Fig.~\ref{figS3} and Fig.~\ref{figS4}). The theoretical description of the antisymmetric $A_{2g}$ response is beyond the Fleury--Loudon formalism \cite{fleuryloudon} and must be treated in second order perturbation theory. Yet the observation of a distinct $A_{2g}$ peak is an experimental fact here and was observed earlier in systems without crystal field excitations as a signature of chirality. Examples are URu$_2$Si$_2$ 
\cite{kung2015,buhot2014} and Co$_3$Sn$_2$S$_2$ \cite{he2025} which, however, are no altermagnets. 

La$_2$CuO$_4$, on the other hand, is the only altermagnet among the insulating antiferromagnetic CuO$_2$ compounds (cuprates) \cite{smejkal2022,smejkal2022a} and has an isolated $A_{2g}$ peak near 4600~cm$^{-1}$ where all other cuprates exhibit only a weak and structureless $A_{2g}$ continuum \cite{chelwani2018}. In both La$_2$CuO$_4$ and MnTe, for different reasons, have ferromagnetic moments which are symmetry compatible with the vertical mirror planes at the origin of the $A_{2g}$ symmetry. It is therefore tempting to associate the altermagnetism in MnTe with the $A_{2g}$ signal although a direct relation requires further studies.\\

The peak at 377~cm$^{-1}$ cannot directly be related to the magnon dispersion. As shown in Fig.~\ref{fig3}, its energy is polarization independent as opposed to its spectral weight which is strongly suppressed in $a(b^\ast c)\bar{a}$ configuration [Fig.~\ref{fig3}~(f)]. The spectral weight exhibits a resonance toward lower excitation energies (longer wavelengths) (Fig.~\ref{figS3}) and has vanished for excitation wavelengths shorter than 488~nm. The mode lies between the two-phonon and the two-magnon features suggesting a combined magnon-phonon excitation. Although zone-center single-magnon excitations can be Raman active through a SO-mediated scattering processes, the small photon momentum prevents direct access to single magnons at $q>0$ near the BZ boundaries. In a higher order Raman process, however, a magnon and a phonon with opposite momenta ${\bf q}_\mathrm{m} = {\bf -q}_\mathrm{ph}$ may be excited simultaneously. As shown in Fig.~\ref{fig4}, the Raman response derived on this basis reproduces the characteristic energy scale and qualitative polarization dependence. Yet the width of the theoretical spectra exceeds that of the experiment. The dominant reason is presumably the unrestricted convolution of the phonon and magnon densities of states, where the coupling is ignorant of the ${\bf q}$-dependent phonon eigenvectors and/or symmetries. Similarly, distortions of the local Mn coordination may alter how the magnetic anisotropy responds to ionic displacements, thereby affecting the strength and symmetry of phonon-assisted one-magnon Raman scattering \cite{ren2026}. Further work, beyond the scope of this study, will be necessary for exploring this momentum dependent coupling. As in the case of the $A_{2g}$ response, the additional peak popping up below $T_{\rm N}$ may be another fingerprint of the structural peculiarities at the heart of the altermagnetism of MnTe.

\section{Magneto-elastic coupling}
The microscopic origin of the combined phonon--magnon excitation can be understood by considering the modulation of the local magnetic anisotropy by lattice displacements. The Mn$^{2+}$ ions possess a high-spin $3d^5$ configuration ($S=5/2$) with quenched orbital angular momentum. Magnetic anisotropy arises through higher-order spin--orbit coupling and depends sensitively on the local coordination environment. The spin Hamiltonian can be written as
\begin{equation}
H_{\mathrm{spin}} =
\sum_{\langle ij\rangle} J_{ij}
\mathbf{S}_i\cdot\mathbf{S}_j
+
\sum_{i,\alpha\beta}
K_{i,\alpha\beta} S_i^\alpha S_i^\beta,
\end{equation}
where $J_{ij}$ denotes the magnetic exchange interactions and $K_{i,\alpha\beta}$ is the symmetric local magnetic anisotropy tensor \cite{yosida1951, Szuszkiewicz2006}. Expanding the latter to first order in the ionic displacements $u_j^\gamma$, and the spin operators about their equilibrium orientations, $\mathbf{S}_i=\eta_i S\hat{\mathbf{n}}+\delta\mathbf{S}_i$, yields the magnetoelastic interaction
\begin{equation}
H_{\mathrm{mp}}^{(1)} =
2S\sum_{ij,\alpha\beta\gamma}
\eta_i
\left.
\frac{\partial K_{i,\alpha\beta}}
{\partial u_j^\gamma}
\right|_{u=0}
u_j^\gamma n^\alpha \delta S_i^\beta,
\end{equation}
where $\hat{\mathbf{n}}$ denotes the direction of the N\'eel vector and $\eta_i=\pm 1$ distinguishes the two magnetic sublattices. Unlike the modulation of isotropic exchange in a collinear magnet, the modulation of off-diagonal anisotropy components generates an interaction linear in both the lattice displacement and the transverse spin fluctuation. This provides a mechanism for the simultaneous creation of a phonon and a single magnon with opposite momenta in Raman scattering.

The resulting contribution to the Raman susceptibility for simultaneous magnon and phonon creation is
\begin{equation}
\begin{split}
\chi_{\mu\nu}''(\Omega)
&\propto \frac{1}{N_q}
\sum_{\mathbf{q},\lambda\sigma}
\left|\mathcal{M}_{\mu\nu}^{\lambda\sigma}(\mathbf{q})\right|^2
\Bigl[1+n_B(\omega_{\mathbf{q}\lambda}^{\mathrm{ph}}) \\
&\quad {}+n_B(\omega_{-\mathbf{q}\sigma}^{\mathrm{m}})\Bigr]
\delta_\Gamma\!\left(
\Omega-\omega_{\mathbf{q}\lambda}^{\mathrm{ph}}
-\omega_{-\mathbf{q}\sigma}^{\mathrm{m}}
\right),
\end{split}
\end{equation}
where $\mathcal{M}_{\mu\nu}^{\lambda\sigma}(\mathbf{q})$ is the polarization-dependent Raman matrix element, $\lambda$ and $\sigma$ label the phonon and magnon branches, respectively, $n_B$ is the Bose distribution function, and $\delta_\Gamma$ represents a broadened energy-conservation function. We evaluate the response throughout the three-dimensional BZ, including all phonon and magnon branches and averaging over three equally populated magnetic domains \cite{amin2024, komatsubara1963}. We note that the derivation of this response is not related to the Fleury--Loudon formalism. Details of the Hamiltonian, Raman vertices, and numerical calculations are provided in the SM \cite{supplement}.

The calculated response exhibits a maximum close to the observed excitation at 377~cm$^{-1}$ (46.7~meV), and captures the predominant $A_{1g}$ character, comparable spectral weights in $c(aa)\bar{c}$ and $c(rr)\bar{c}$ polarizations, and the strong suppression in crossed $a(b^\ast c)\bar{a}$ polarization (Fig.~\ref{fig4}). The strong dependence on incident photon energy (Fig.~\ref{figS3}) further suggests that resonant electronic intermediate states may play an important role in determining the phonon–magnon Raman vertex.

In a broader context, magnetoelastic coupling is of particular interest for spintronics, as it enables the manipulation of magnetic degrees of freedom via phonons. While magnetoelastic coupling has previously been discussed in terms of exchange striction \cite{bossini2020}, the anisotropy modulation mechanism discussed here offers a qualitatively different route towards ultrafast magnetic control, making MnTe a promising platform for future time-domain studies.\\

In conclusion, polarization- and temperature-resolved Raman measurements on MnTe reveal two-phonon and two-magnon excitations together with an additional magnetic feature near 377~cm$^{-1}$ (46.7~meV). Two-phonon and two-magnon excitations are consistent with infrared and neutron scattering experiments, respectively, and follow from conventional theory. The additional observation of an antisymmetric magnetic Raman response in $A_{2g}$ symmetry is compatible with weak ferromagnetism and chirality and raises the possibility of unconventional resonant scattering processes associated with the altermagnetic spin excitations. The peak at 377~cm$^{-1}$ which unexpectedly pops up below $T_{\rm N}$ is attributed to a phonon-assisted one-magnon Raman process enabled by the modulation of the local magnetic anisotropy tensor through lattice displacements. Calculations incorporating the three-dimensional phonon and magnon dispersions reproduce the characteristic energy scale of this excitation and thus demonstrate magneto-elastic coupling in MnTe.

\section{Acknowledgments}
We acknowledge very useful discussions with Jeroen van den Brink, Mengli Hu, and Andreas Kreisel. Christian Blum and Robert Kluge polished the MnTe crystals and Alexander Mistonov characterized them by XRD. The research was supported by the German Research Foundation (DFG) through SFB 1143 (project-id247310070), the Würzburg-Dresden Cluster of Excellence on Complexity, Topology and Dynamics in Quantum Matter ctd.qmat (EXC 2147, project-id 390858490). We also gratefully acknowledge the support provided by the DRESDEN-concept alliance of research institutions. TPD and EGL acknowledge support from the U.S. Department of Energy, Office of Basic Energy Sciences, Division of Materials Sciences and Engineering. TPD acknowledges support from the Alexander von Humboldt Foundation for financial support during his stay in Germany. EGL acknowledges support from the Advanced Light Source. DFT calculations were performed on resources of the National Energy Research Scientific Computing Center (NERSC), a Department of Energy Office of Science User Facility, using NERSC award BES-ERCAP0031424. RH, MK, and TB acknowledge support by the German Research Foundation (DFG) via Grant HA2071/12-3 (Project number 401741989) and the German Academic Exchange Service (DAAD) through project 57819306. KU acknowledges support from the Ministry of Education, Youth and Sports of the Czech Republic under project Nos.~LM2023065 and CZ.02.01.01/00/22\_008/0004594. HR acknowledges support from the TERAFIT project (No.~CZ.02.01.01/00/22\_008/0004594), the Dioscuri Program (No.~LV23025), and the German Research Foundation (DFG, Project No.~581406176).

\bibliography{refs}

\clearpage
\newpage
\pagebreak
\widetext
\begin{center}
\textbf{\large Supplementary material for ``Spin waves, spin-lattice coupling and chirality in altermagnetic MnTe"}
\end{center}

\setcounter{equation}{0}
\setcounter{figure}{0}
\setcounter{table}{0}
\setcounter{page}{1}
\makeatletter
\renewcommand{\theequation}{S\arabic{equation}}
\renewcommand{\thefigure}{S\arabic{figure}}
\renewcommand{\bibnumfmt}[1]{[S#1]}

\vspace{\intextsep}

\subsection{Methods}
\subsubsection{Crystal growth}
Single crystals of MnTe having a structure as depicted in Fig.~\ref{fig1} were grown by a Bridgman-type method, similar to that reported by Komatsubara~\cite{komatsubara1963} and Zanmarchi~\cite{Zanmarchi1967}. Stoichiometric amounts of 99.9998\% Mn (Puremat Tech.) and 99.9999\% Te (Mateck) were filled in a point bottom alumina crucible (PBA12, Almath) and sealed in a quartz ampule under high vacuum ($\sim10^{-6}$~mbar). The ampule was placed in a vertical gradient furnace and slowly heated to 1130~$^\circ$C. The ampule was then slowly cooled down over two days from 1130~$^\circ$C to 900~$^\circ$C. A large single crystal with a diameter of about 10~mm and a length of approximately 20~mm was obtained. As in other MnTe crystals, small cavities and spurious MnTe$_2$ precipitates were present along the $c$~axis. The samples were carefully examined by energy-dispersive x-ray spectroscopy, and surface regions containing significant impurities could be avoided during the measurements \cite{li2024}. The N\'eel temperature was determined by magnetometry to be $T_\mathrm{N}$=307\,K. Prior to the measurements on the $a\text{-}b^{\ast}$ plane and the $b^{\ast}\text{-}c$ plane, both surfaces were polished to a final grain size of $0.5~\mu\mathrm{m}$. The crystallographic orientation was determined by Laue diffraction with an accuracy of better than $\pm 1^\circ$.

\subsubsection{Raman scattering experiment}
Raman measurements were performed using single-frequency diode-pumped solid-state lasers operating at 532~nm (Coherent Sapphire 532 SF NX) and 561~nm (Cobolt 08-01 Series). Excitation wavelengths between 457 and 514~nm were provided by an Ar$^+$-ion laser (Coherent Innova C300). The polarized laser beam was focused onto the sample at an angle of incidence of approximately $68^\circ$ (pseudo-Brewster condition) with respect to the surface normal. The spot size was approximately $50\times 120~\mu{\rm m}^2$, and the absorbed laser power was set at $P_L=3.6$~mW for $a\text{-}b^\ast$ plane and $P_L=2.3$~mW for $b^\ast\text{-}c$ plane. In this way the heating in the spot was limited to 10~K at low temperature. The sample was mounted with good thermal contact on the cold finger of a He-flow cryostat having a cryogenically pumped vacuum of approximately $10^{-6}$~mbar. The measurements were performed at temperatures in the range between 15 and 330~K. To extract the imaginary part of the susceptibility $\chi''$ from the measured intensity we applied the Bose factor as explained in \cite{devereaux2007}. Linear and circular polarizations of the inelastically scattered light were selected to enable a full symmetry analysis. The photons were spectrally analyzed using a subtractive Jarrell–Ash spectrometer (JA 25-100) with holographic gratings having 2360 grooves/mm and detected with a nitrogen-cooled Pylon CCD camera (Princeton Instruments, PYLON $1340\times100$ B/I GR1 DD EXCELON) operated at a sensor temperature of $-120^\circ\mathrm{C}$. The Raman spectra, covering energy shifts from 20 to 5000~cm$^{-1}$ were acquired with a spectral resolution of better than 5~cm$^{-1}$. 

\subsubsection{Symmetry decomposition}
\begin{figure}[h]
    \centering
    \includegraphics{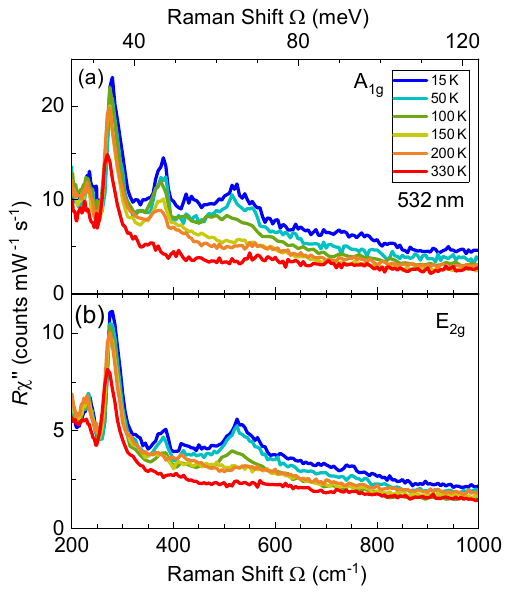}
    \caption{\textbf{$A_{1g}$ and $E_{2g}$ symmetries in the range 200--1000~cm$^{-1}$ and 15--330~K.} (a) $A_{1g}$ is calculated by \(I_{aa}-\tfrac{1}{4}(I_{rl}+I_{lr})\), whereas $E_{2g}$ in (b) was deduced directly using \(\tfrac{1}{4}(I_{rl}+I_{lr})\). As described in Fig.~\ref{fig3}, two-phonon, phonon-magnon, and two-magnon peaks are observed, and in general more pronounced in $A_{1g}$ than $E_{2g}$.}
    \label{figS1}
\end{figure}

The Raman spectra of a given polarization configuration usually projects a sum of two symmetries (irreducible representations), 
\begin{eqnarray}
I_{aa} &=& I_{A_{1g}}+I_{E_{2g}}\nonumber\\ 
I_{ab^\ast} &=& I_{A_{2g}}+I_{E_{2g}}\nonumber\\ I_{rr}=I_{ll} &=& I_{A_{1g}}+I_{A_{2g}}\nonumber\\
I_{rl}=I_{lr} &=& 2 I_{E_{2g}}\nonumber
\end{eqnarray}
The $A_{1g}$ and $E_{2g}$ symmetries were calculated using these equations, spectra are shown in Fig.~\ref{figS1}. For the decomposition only the crystal symmetry of MnTe ($P6_3/mmc$) is used which neglects the symmetry lowering associated with the orientation of the N\'eel vector. Recently reported local structural distortions \cite{ren2026} may introduce additional symmetry lowering independent of the magnetic ordering. But spatial averaging over structural and micrometer-sized magnetic domains \cite{amin2024} may approximately restore the parent symmetry.

\subsubsection{Circular dichroism}
\begin{figure}[h]
    \centering
    \includegraphics{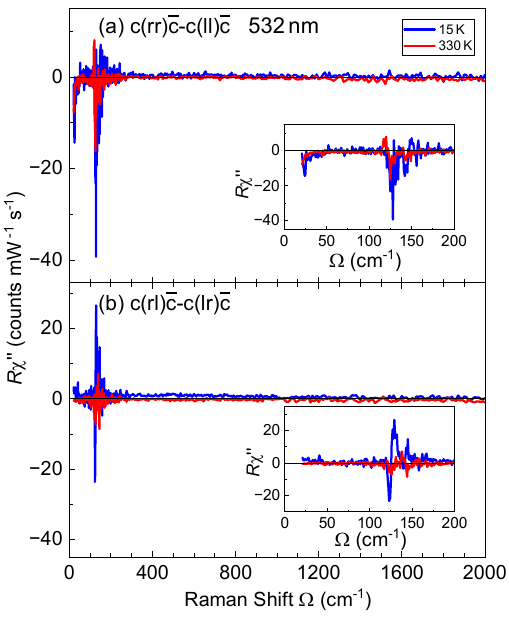}
    \caption{\textbf{Comparison of the spectra measured with circular polarizations.} (a) and (b) show the differences $c(rr)\bar{c}$-$c(ll)\bar{c}$, and $c(rl)\bar{c}$-$c(lr)\bar{c}$ polarizations, respectively. To within the experimental accuracy we do not find any indications of dichroism.}
    \label{figS2}
\end{figure}

\begin{figure}[t]
    \centering
    \includegraphics{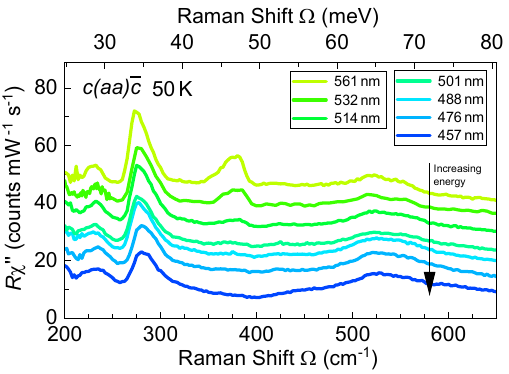}
    \caption{\textbf{Dependence of the spectra on the excitation energy (resonances) in $c(aa)\bar{c}$ polarization at 50~K.} Spectra are vertically offset for clarity by 5~counts~mW$^{-1}$~s$^{-1}$. The peaks at 230 and 377~cm$^{-1}$ change intensity to within a factor of two between excitation with blue (457~nm) and yellow (561~nm). The two-magnon response is not very sensitive to the excitation energy.}
    \label{figS3}
\end{figure}

To test for circular dichroism, we compare Raman spectra recorded with opposite incident helicities in both the co-circular and cross-circular configurations. Fig.~\ref{figS2}(a) shows the co-circular intensity difference $I_{rr}-I_{ll}$, and Fig.~\ref{figS2}(b) shows the cross-circular difference $I_{rl}-I_{lr}$. The residual features near 125~cm$^{-1}$ reach approximately 4\% of the phonon peak intensity (about 1000~$\mathrm{counts~mW^{-1}~s^{-1}}$). We attribute these features primarily to the finite reproducibility of the spectrometer's wavenumber setting ($\pm 0.2~\mathrm{cm}^{-1}$). A small relative shift between two otherwise identical spectra produces a residual on the steep flanks of a phonon peak when the spectra are subtracted. Within experimental accuracy, we resolve no circular dichroism in either configuration.

\subsubsection{Different excitation wavelengths}
To examine how the Raman response depends on excitation energy, we measured spectra at \(50~\mathrm{K}\) in the $c(aa)\bar{c}$ configuration, with both the incident and scattered light linearly polarized along $a$ as shown in Fig.~\ref{figS3}. The intensities of the peaks at \(230\) and \(377~\mathrm{cm}^{-1}\) vary by at most a factor of two between blue (\(457~\mathrm{nm}\)) and yellow (\(561~\mathrm{nm}\)) excitation. The two-magnon response shows only a weak dependence on excitation energy over this range. To examine the excitation-energy dependence of the \(A_{2g}\) response, we measured Raman spectra at \(50~\mathrm{K}\) using \(501\) and \(561~\mathrm{nm}\) excitation in all the polarization configurations required to extract this symmetry channel. We compared the resulting \(A_{2g}\) spectra with the \(532~\mathrm{nm}\) data over the Raman-shift range \(200\text{--}1000~\mathrm{cm}^{-1}\) as shown in Fig.~\ref{figS4}. The two-magnon peak appears near \(525~\mathrm{cm}^{-1}\) at all three excitation wavelengths and broadens with increasing excitation energy.

\subsubsection{Smoothing of the spectra}
To reduce the noise in the $A_{2g}$ Raman response, integration times of up to 200~s per data point were used in the spectral range up to 2000~cm$^{-1}$. The spectra were smoothed using four successive passes of a five-point, second-order Savitzky--Golay filter in the range from 200 to 2000~cm$^{-1}$. The combination of long integration times and smoothing kept the noise level below approximately 0.2~counts\,mW$^{-1}$\,s$^{-1}$ in the spectral range up to 2000~cm$^{-1}$, as illustrated in Fig.~\ref{figS5}.

\subsubsection{Spectral weight}
\begin{figure}[t]
    \centering
    \includegraphics{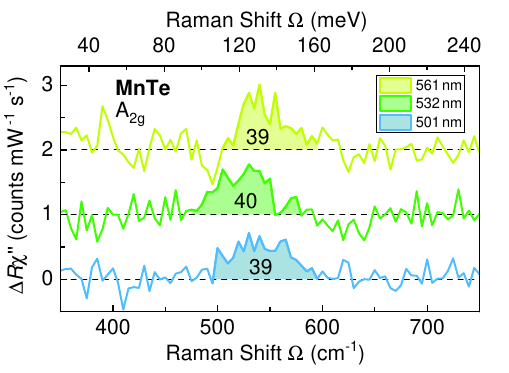}
    \caption{Spectral weight of the \textbf{$A_{2g}$ two-magnon maximum at 50~K at different excitation wavelengths.} A linear function was subtracted from each spectrum to obtain the spectral weight, as indicated by the colored areas. The spectra are vertically offset by 1~counts~mW$^{-1}$~s$^{-1}$. Spectral weights are displayed in units of counts~mW$^{-1}$~s$^{-1}$~cm$^{-1}$. We note that the low signal intensity leads to substantial uncertainty in these values.}

    \label{figS4}
\end{figure}

\begin{figure}[t]
    \centering
    \includegraphics{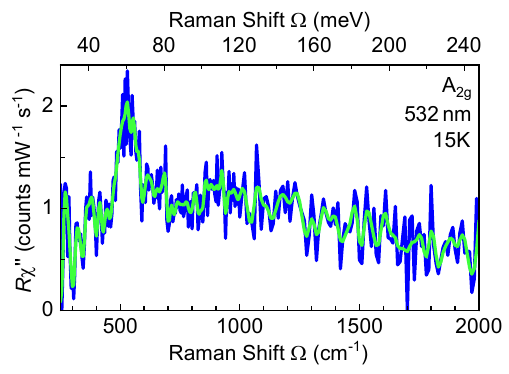}
    \caption{\textbf{Result of the smoothing procedure (green) applied to the $A_{2g}$ spectrum at 15~K (blue).}}
    
    \label{figS5}
\end{figure}

\begin{figure}
    \centering
    \includegraphics{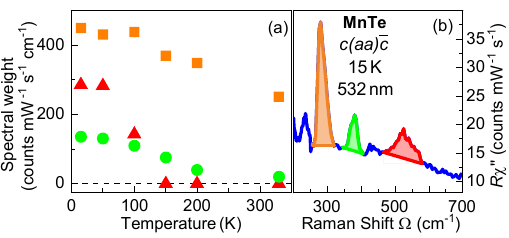}
    \caption{\textbf{Spectral weights of the two-phonon, two-magnon, and phonon-assisted one-magnon peaks.} The figure on the right shows how the spectral weights were obtained from the spectra of Fig.~\ref{fig3}~(a) in polarization configuration $c(aa)\bar{c}$. Since a two-magnon signal was unresolvable at 150~K and above, the spectral weights were set to 0.} 
    \label{figS6}
\end{figure}

The spectral weights contained in the peaks at 278~cm$^{-1}$, 377~cm$^{-1}$, and 525~cm$^{-1}$ were obtained by subtracting a linear function from each peak before integration. Results are displayed in Fig.~\ref{figS6}. The same procedure was applied to the peaks in $A_{2g}$ symmetry as shown in Fig.~\ref{figS4}.


\clearpage
\subsection{Theoretical methods}

\subsubsection{Magnetic Hamiltonian and spin-wave excitations}

The magnetic excitations of $\alpha$-MnTe are described
using the spin Hamiltonian
\begin{equation}
H_{\mathrm{spin}} =
\sum_{\langle ij\rangle} J_{ij}
\mathbf{S}_i\cdot\mathbf{S}_j
+
\sum_i \left[
D_y(S_i^y)^2+D_z(S_i^z)^2
\right],
\label{eq:supp_Hspin}
\end{equation}
where $S=5/2$ and $J_{ij}$ denotes the exchange interaction between Mn ions. The crystallographic $c$ axis is taken along $z$, and the ordered moment of the reference
magnetic domain is taken along $x$. The parameters $D_y$ and $D_z$ describe the in-plane and out-of-plane single-ion anisotropies, respectively. For comparability to previous studies, we retain $x$, $y$, and $z$ here, corresponding to $a$, $b^\ast$, and $c$, respectively. The exchange parameters used in the calculations are listed in Table~\ref{tab:supp_exchange}. We adopted these values from Ref.~\cite{liu2_2026}, where the authors obtained them by fitting the inelastic neutron scattering spectra of
\(\alpha\)-MnTe. The longer-range exchange interactions $J_{10}$ and $J_{11}$ are retained in order to incorporate the momentum-dependent splitting of the magnon branches associated with the altermagnetic state. 

\begin{table}[h]
\centering
\caption{Magnetic exchange and single-ion anisotropy
parameters used in the spin-wave calculations, derived from fitting neutron scattering data \cite{liu2024}.
Positive exchange constants denote antiferromagnetic
interactions. All energies are given in meV.}
\label{tab:supp_exchange}
\begin{tabular}{lc}
\hline\hline
Parameter & Value (meV) \\
\hline
$J_1$    & 3.9900  \\
$J_2$    & -0.1200 \\
$J_3$    & 0.4720  \\
$J_{4}$--$J_{9}$ & 0 \\
$J_{10}$ & 0.0681  \\
$J_{11}$ & -0.0221 \\
$D_y$    & 0       \\
$D_z$    & 0.0482  \\
\hline\hline
\end{tabular}
\end{table}

The spin-wave excitations are obtained by expanding Eq.~(\ref{eq:supp_Hspin}) to quadratic order in transverse spin fluctuations about the collinear antiferromagnetic ground state,
\begin{equation*}
\mathbf{S}_i =
\eta_i S\hat{\mathbf{n}}+\delta\mathbf{S}_i,
\end{equation*}
where $\eta_i=\pm1$ distinguishes the two magnetic
sublattices and $\hat{\mathbf{n}}$ is the direction of
the staggered magnetization.

Diagonalization of the linearized spin-wave equations yields the magnon energies
$\omega_{\mathbf{q}\sigma}^{\mathrm{m}}$ and the corresponding transverse spin matrix elements
\begin{equation*}
U_{s\sigma}^{\alpha}(\mathbf{q}) =
\langle 1_{\mathbf{q}\sigma}|
S_s^\alpha(-\mathbf{q})|0\rangle,
\end{equation*}
where $s$ labels the magnetic sublattice and $\sigma$
labels the magnon branch. 

\subsubsection{Two-magnon Raman scattering}

The conventional two-magnon Raman response is calculated using a generalized Fleury--Loudon scattering operator,
\begin{equation}
R_{\mu\nu}^{\mathrm{2M}} =
\sum_{\langle ij\rangle}
\gamma_{ij}J_{ij}
\hat{d}_{ij}^{\mu}\hat{d}_{ij}^{\nu}
\mathbf{S}_i\cdot\mathbf{S}_j,
\label{eq:supp_FL}
\end{equation}
where $\hat{\mathbf{d}}_{ij}$ is the unit vector connecting
the two magnetic ions and $\mu,\nu$ denote the photon
polarization directions. The dimensionless coefficients
$\gamma_{ij}$ account for the relative Raman coupling
strengths of the different exchange pathways. The
conventional Fleury--Loudon approximation corresponds
to taking all $\gamma_{ij}$ equal. 

Expanding Eq.~(\ref{eq:supp_FL}) to quadratic order in the spin-wave operators gives the two-magnon creation part of the Raman operator,
\begin{equation}
R_{\mu\nu}^{\mathrm{2M},+} =
\sum_{\mathbf{q},\sigma\sigma'}
M_{\mu\nu}^{\sigma\sigma'}(\mathbf{q})
a_{\mathbf{q}\sigma}^{\dagger}
a_{-\mathbf{q}\sigma'}^{\dagger}.
\end{equation}
Here $M_{\mu\nu}^{\sigma\sigma'}(\mathbf{q})$
denotes the Raman matrix element for the simultaneous creation of two magnons in branches $\sigma$ and $\sigma'$ with momenta $\mathbf{q}$ and $-\mathbf{q}$, respectively. To evaluate this matrix element, we express the quadratic part of the
Fleury--Loudon operator in the bosonic Nambu basis,
\begin{equation*}
R_{\mu\nu}^{\mathrm{2M}} =
\frac{1}{2}\sum_{\mathbf{q}}
\Psi_{\mathbf{q}}^\dagger
\mathcal{R}_{\mu\nu}(\mathbf{q})
\Psi_{\mathbf{q}}
+\mathrm{const.},
\end{equation*}
where
\begin{equation*}
\Psi_{\mathbf{q}} =
(c_{\mathbf{q}A},c_{\mathbf{q}B},
c_{-\mathbf{q}A}^\dagger,
c_{-\mathbf{q}B}^\dagger)^{\mathsf{T}}.
\end{equation*}
Transforming to the magnon eigenbasis using the bosonic Bogoliubov transformation $T_{\mathbf{q}}$
yields the Raman vertex
\begin{equation*}
\widetilde{\mathcal{R}}_{\mu\nu}(\mathbf{q}) =
T_{\mathbf{q}}^\dagger
\mathcal{R}_{\mu\nu}(\mathbf{q})
T_{\mathbf{q}}.
\end{equation*}
The two-magnon creation matrix elements are obtained from the anomalous block of
$\widetilde{\mathcal{R}}_{\mu\nu}(\mathbf{q})$.

Since the Raman operator is linear in the exchange Raman couplings, the matrix element can be decomposed into contributions from the individual exchange pathways,
\begin{equation*}
M_{\mu\nu}^{\sigma\sigma'}(\mathbf{q}) =
\sum_n \gamma_n
M_{\mu\nu,n}^{\sigma\sigma'}(\mathbf{q}).
\end{equation*}
The contributions from different exchange pathways are summed coherently before evaluating the scattering intensity.

Within linear spin-wave theory, the corresponding Stokes scattering intensity is
\begin{align*}
I_{\mu\nu}^{\mathrm{2M}}(\Omega)
\propto {}&
\frac{1}{N_q}
\sum_{\mathbf{q},\sigma\sigma'}
\left|
M_{\mu\nu}^{\sigma\sigma'}(\mathbf{q})
\right|^2
[1+n_B(\omega_{\mathbf{q}\sigma}^{\mathrm{m}})]
[1+n_B(\omega_{-\mathbf{q}\sigma'}^{\mathrm{m}})]
 L_{\Gamma}\left(
\Omega-\omega_{\mathbf{q}\sigma}^{\mathrm{m}}
-\omega_{-\mathbf{q}\sigma'}^{\mathrm{m}}
\right),
\label{eq:supp_I2M}
\end{align*}
where $n_B$ is the Bose distribution function and
\begin{equation*}
L_{\Gamma}(x)=
\frac{1}{\pi}\frac{\Gamma}{x^2+\Gamma^2}
\end{equation*}
is a normalized Lorentzian with half width at half maximum $\Gamma$.

The vertical interplane exchange $J_1$ contributes directly only to the $ZZ$ component of the exchange Raman tensor, whereas the oblique interplane exchange $J_3$ provides the dominant contribution to the in-plane response. In the $ZZ$ geometry, the amplitudes associated with $J_1$ and $J_3$ interfere destructively. The conventional Fleury--Loudon approximation substantially overestimates the measured $ZZ$ two-magnon intensity. We therefore allow the Raman coefficient $\gamma_1$ associated with the vertical exchange pathway to differ from unity, while keeping $\gamma_2=\gamma_3=\gamma_{10}=\gamma_{11}=1$.

For conventional two-magnon scattering involving magnons of opposite momenta and chiralities, the altermagnetic splitting cancels in the combined excitation energy in the spin-rotation-symmetric limit, suggesting a relatively weak sensitivity of the two-magnon spectrum to altermagnetism.

\subsubsection{Lattice dynamics}

The lattice dynamics are described using an effective harmonic force-constant model with independent longitudinal and transverse spring constants for four classes of interatomic bonds. The force constants were determined by fitting to phonon energies and displacement patterns obtained from density functional theory calculations performed with the Vienna ab initio Simulation Package (VASP) using the PBE exchange-correlation functional (A-type antiferromagnetic ordering, plane-wave cutoff of 350~eV, and force convergence threshold of 10$^{-6}$~eV/\AA) interfaced with Phonopy on a 3x3x3 supercell (108 atoms) with acoustic sum rule enforcement \cite{kresse1996,perdew1996,togo2023}. In particular, phonon frequencies and complex eigenvectors were extracted along the out-of-plane $\Gamma \rightarrow$~A dispersion and at the zone-boundary A point, $\mathbf{q}=(0,0,0.5)$ in reciprocal lattice units to constrain the effective harmonic model. The resulting dynamical matrix was diagonalized throughout the three-dimensional Brillouin zone to obtain the phonon dispersions and eigenvectors entering the Raman matrix elements. 
The lattice constants are $a=4.17$~\AA\ and
$c=6.71$~\AA, and the atomic masses are
$M_{\mathrm{Mn}}=54.938$~amu and
$M_{\mathrm{Te}}=127.60$~amu.

For a bond connecting atoms $\kappa$ and $\kappa'$, we introduce longitudinal and transverse force constants $k_L$ and $k_T$, respectively. The corresponding bond force tensor is
\begin{equation*}
\mathbf{K}_b =
k_{T,b}\mathbf{1}
+
(k_{L,b}-k_{T,b})
\hat{\mathbf{d}}_b\hat{\mathbf{d}}_b^{\mathsf{T}},
\label{eq:supp_force}
\end{equation*}
where $\hat{\mathbf{d}}_b$ is the unit vector along the bond. The harmonic lattice Hamiltonian is
\begin{equation*}
H_{\mathrm{ph}} =
\sum_i\frac{\mathbf{p}_i^2}{2M_i}
+
\frac{1}{2}\sum_{b=(ij)}
(\mathbf{u}_j-\mathbf{u}_i)^{\mathsf{T}}
\mathbf{K}_b
(\mathbf{u}_j-\mathbf{u}_i),
\end{equation*}
where each bond is counted once.

The phonon frequencies and mass-weighted polarization vectors are obtained by diagonalizing the corresponding $12\times12$ dynamical matrix,
\begin{equation*}
D(\mathbf{q})\mathbf{e}_{\lambda}(\mathbf{q})
=
f_{\mathbf{q}\lambda}^{\,2}
\mathbf{e}_{\lambda}(\mathbf{q}),
\end{equation*}
with the normalization
\begin{equation*}
\sum_{\kappa,\alpha}
|e_{\kappa\alpha,\lambda}(\mathbf{q})|^2=1.
\end{equation*}
Here $f_{\mathbf{q}\lambda}$ is the ordinary phonon
frequency in THz. The phonon energy is obtained using
$\omega_{\mathbf{q}\lambda}^{\mathrm{ph}}
=h f_{\mathbf{q}\lambda}$.

The force constants used in the lattice-dynamical calculations are listed in Table~\ref{tab:supp_phonons}. These parameters yield a zone-center infrared-active optical $A_{2u}$ phonon energy of 17.2~meV, consistent with the experimental value. All twelve phonon branches are retained in the calculation of the phonon--magnon Raman response.

\begin{table}[h]
\centering
\caption{Longitudinal ($k_L$) and transverse ($k_T$) force constants used in the harmonic lattice model. The force constants are expressed in amu\,THz$^2$, with THz denoting ordinary frequency.}
\label{tab:supp_phonons}
\begin{tabular}{lccc}
\hline\hline
Bond & Distance (\AA) & $k_L$ & $k_T$ \\
\hline
Mn--Te (1) & 2.9343 & 81.6049  & 44.4358 \\
Mn--Te (2) & 5.0989 & 46.5848  & 55.0346 \\
Mn--Mn     & 3.3550 & 72.8202  & 10.9229 \\
Te--Te     & 4.1294 & 110.6370 & 40.5158 \\
\hline\hline
\end{tabular}
\end{table}

\begin{figure}[t]
    \centering
\includegraphics{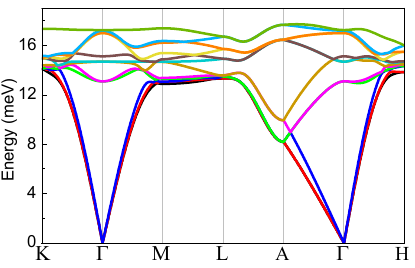}
    \caption{\textbf{Phonon dispersion.} Calculated phonon dispersions along the momentum
path $K(\frac13,\frac13,0)-\Gamma(0,0,0)-M(-\frac12,0,0)-L(-\frac12,0,\frac12)
-A(0,0,\frac12)-\Gamma-H(\frac13,\frac13,\frac12)$ in reciprocal lattice units. All twelve phonon branches are obtained using the parameters defined in the text.}
    \label{figS7}
\end{figure}

The zone-center vibrational representation is
\begin{equation*}
\Gamma_{\mathrm{vib}} =
2A_{2u}+2E_{1u}+B_{1g}+B_{2u}+E_{2g}+E_{2u},
\end{equation*}
with acoustic representation
$\Gamma_{\mathrm{ac}}=A_{2u}+E_{1u}$.
All twelve phonon branches as shown in fig.~\ref{figS7} are retained in the finite-momentum phonon--magnon Raman calculation. No individual optical phonon branch is assumed a priori to dominate the response.

The zone center modes are given in Table~\ref{tab:optical_phonons}.
\begin{table}[htbp]
\caption{Calculated zone-center optical phonon energies and their symmetry assignments in MnTe, obtained using the rescaled force constants of
Table~\ref{tab:supp_phonons}. The nine optical branches comprise three doubly degenerate modes and three nondegenerate modes.}
\label{tab:optical_phonons}
\begin{ruledtabular}
\begin{tabular}{lcc}
Symmetry & Degeneracy & Energy (meV) \\
\hline
$E_{2g}$ & 2 & 13.09 \\
$E_{2u}$ & 2 & 14.69 \\
$B_{1g}$ & 1 & 15.13 \\
$E_{1u}$ & 2 & 17.00 \\
$A_{2u}$ & 1 & 17.20 \\
$B_{2u}$ & 1 & 17.25 \\
\end{tabular}
\end{ruledtabular}
\end{table}

In particular, there is no zone-center optical phonon transforming as $A_{1g}$. The mode
corresponding to opposite $c$-axis displacements of the Mn and Te ions transforms instead as $A_{2u}$ and is infrared active.

\subsubsection{Magnetoelastic interaction}

The local magnetic anisotropy arises from spin--orbit coupling in the crystal-field environment of the Mn ions. For an orbitally nondegenerate electronic ground state, second-order perturbation theory in the spin--orbit interaction gives the local anisotropy tensor
\begin{equation*}
K_{i,\alpha\beta} =
-\lambda_{\mathrm{SO}}^2
\sum_{n\ne0}
\frac{
\mathrm{Re}\left[
\langle0|L_i^\alpha|n\rangle
\langle n|L_i^\beta|0\rangle
\right]
}{E_n-E_0},
\label{eq:supp_SOC}
\end{equation*}
where $\lambda_{\mathrm{SO}}$ is the spin--orbit coupling constant and $|n\rangle$ denotes an excited electronic state of energy $E_n$.

The electronic excitation energies and orbital matrix elements depend on the instantaneous ionic positions. Expanding the anisotropy tensor about the equilibrium structure gives
\begin{equation*}
K_{i,\alpha\beta}(\{u\}) =
K_{i,\alpha\beta}^{(0)}
+
\sum_{j,\gamma}
\Lambda_{ij}^{\alpha\beta,\gamma}u_j^\gamma
+\mathcal{O}(u^2),
\end{equation*}
where
\begin{equation*}
\Lambda_{ij}^{\alpha\beta,\gamma} =
\left.
\frac{\partial K_{i,\alpha\beta}}
{\partial u_j^\gamma}
\right|_{u=0}.
\end{equation*}
The corresponding magnetoelastic interaction is
\begin{equation*}
H_{\mathrm{mp}} =
\frac{1}{2}
\sum_{ij,\alpha\beta\gamma}
\Lambda_{ij}^{\alpha\beta,\gamma}
u_j^\gamma
\{S_i^\alpha,S_i^\beta\},
\end{equation*}
where $\{A,B\}=AB+BA$ denotes the anticommutator, ensuring the Hermiticity of the magnetoelastic Hamiltonian. Expanding about the collinear magnetic ground state
and retaining terms linear in both the lattice displacement and transverse spin fluctuation yields
\begin{equation*}
H_{\mathrm{mp}}^{(1)} =
2S\sum_{ij,\alpha\beta\gamma}
\eta_i
\Lambda_{ij}^{\alpha\beta,\gamma}
u_j^\gamma n^\alpha\delta S_i^\beta.
\label{eq:supp_Hmp_linear}
\end{equation*}
For the reference magnetic domain with the ordered moment along $x$, this becomes
\begin{align*}
H_{\mathrm{mp}}^{(1)} =
2S\sum_{ij,\gamma}\eta_i u_j^\gamma
\big[
&\Lambda_{ij}^{xy,\gamma}\delta S_i^y
+\Lambda_{ij}^{xz,\gamma}\delta S_i^z
\big].
\end{align*}
The off-diagonal anisotropy components thus provide a direct coupling between a lattice displacement and a single transverse spin excitation. In contrast, the modulation of isotropic exchange interactions in a collinear magnet generates no term linear in the transverse spin fluctuations. This distinction follows from
\begin{align*}
\mathbf{S}_i\cdot\mathbf{S}_j
=
\eta_i\eta_jS^2
+
S\hat{\mathbf{n}}\cdot
(\eta_i\delta\mathbf{S}_j+
\eta_j\delta\mathbf{S}_i)
+
\delta\mathbf{S}_i\cdot\delta\mathbf{S}_j,
\end{align*}
where the term linear in $\delta\mathbf{S}$ vanishes because the spin fluctuations are transverse to the ordered moment. The anisotropy-modulation mechanism therefore permits the simultaneous creation of a phonon and a single magnon with opposite momenta, without requiring a finite momentum transfer from the photons.

\subsubsection{Effective phonon--magnon Raman vertex}

A microscopic evaluation of the derivatives of the magnetic anisotropy tensor would require an electronic structure calculation including spin--orbit coupling for the displaced lattice configurations. Here we adopt a geometric approximation in which the anisotropy modulation is related to changes in the orientation of the nearest-neighbor Mn--Te bonds.

For a bond $b$ connecting Mn site $s$ to a neighboring Te ion $\kappa_b$, the mass weighted relative displacement associated with phonon branch $\lambda$ is
\begin{equation*}
\boldsymbol{\xi}_{sb}^{\lambda}(\mathbf{q}) =
\frac{\mathbf{e}_{\kappa_b,\lambda}(\mathbf{q})}
{\sqrt{M_{\mathrm{Te}}}}
e^{i\mathbf{q}\cdot\mathbf{d}_{sb}}
-
\frac{\mathbf{e}_{s,\lambda}(\mathbf{q})}
{\sqrt{M_{\mathrm{Mn}}}},
\end{equation*}
where $\mathbf{d}_{sb}$ is the equilibrium bond vector. The eigenvectors are expressed in the atomic-position Bloch convention.

The corresponding change in the bond direction is
\begin{equation*}
\delta\hat{\mathbf{d}}_{sb}^{\lambda}(\mathbf{q}) =
\frac{
\left(
\mathbf{1}
-\hat{\mathbf{d}}_{sb}
\hat{\mathbf{d}}_{sb}^{\mathsf{T}}
\right)
\boldsymbol{\xi}_{sb}^{\lambda}(\mathbf{q})
}{|\mathbf{d}_{sb}|}.
\end{equation*}
We define the geometric anisotropy-modulation tensor
\begin{align*}
G_{s,\alpha\beta}^{\lambda}(\mathbf{q}) =
\sum_b \big[
&\hat{d}_{sb}^{\alpha}
\delta\hat{d}_{sb}^{\beta,\lambda}(\mathbf{q})
+
\delta\hat{d}_{sb}^{\alpha,\lambda}(\mathbf{q})
\hat{d}_{sb}^{\beta}
\big],
\end{align*}
where the sum extends over the nearest-neighbor Te coordination shell of the Mn ion.

For the reference domain, the effective Raman matrix element used in the numerical calculation has the form
\begin{align}
\mathcal{M}_{\mu\nu}^{\lambda\sigma}(\mathbf{q})
=
\frac{2S F_{\mu\nu}(\mathbf{q})}
{\sqrt{\omega_{\mathbf{q}\lambda}^{\mathrm{ph}}}}
\sum_{s,T=y,z}
\eta_s \rho_{\mu\nu}^{(T)}
G_{s,xT}^{\lambda}(\mathbf{q})
U_{s\sigma}^{T}(-\mathbf{q}),
\label{eq:supp_Mmp}
\end{align}
where the sublattice phase factors are included consistently with the atomic-position Bloch convention. An overall coupling constant and the constant part of the phonon zero-point displacement prefactor are absorbed into the intensity normalization.

The dimensionless coefficients $\rho_{\mu\nu}^{(T)}$ describe the phenomenological coupling to the photon polarizations. The two symmetric tensors used in the calculations are
\begin{equation*}
\rho^{(y)} =
\begin{pmatrix}
1.00 & 0    & 0.15 \\
0    & 1.00 & 0.10 \\
0.15 & 0.10 & 0.60
\end{pmatrix},
\end{equation*}
and
\begin{equation*}
\rho^{(z)} =
\begin{pmatrix}
0.80 & 0    & 0.10 \\
0    & 0.80 & 0.18 \\
0.10 & 0.18 & 0.50
\end{pmatrix}.
\end{equation*}
These coefficients are held fixed in the simultaneous fit of the experimental polarization spectra.

The additional momentum-dependent form factors $F_{\mu\nu}(\mathbf{q})$ are constructed from lattice harmonics. Writing $\mathbf{q}=(h,k,l)$ in reduced reciprocal coordinates, we define
\begin{equation*}
\phi_1=2\pi h,\qquad
\phi_2=2\pi k,\qquad
\phi_3=2\pi(h+k).
\end{equation*}
The totally symmetric and in-plane anisotropic harmonics are
\begin{align*}
f_A &=
\frac{\cos\phi_1+\cos\phi_2+\cos\phi_3}{3},
\\
f_{E,1} &=
\frac{2\cos\phi_1-\cos\phi_2-\cos\phi_3}{3},
\\
f_{E,2} &=
\frac{\cos\phi_2-\cos\phi_3}{\sqrt{3}},
\end{align*}
while the mixed in-plane and out-of-plane harmonics are
\begin{align*}
f_{xz}={}&
\frac{2}{3}\sin(\pi l)
\left(
\sin\phi_1-\frac{1}{2}\sin\phi_2
+\frac{1}{2}\sin\phi_3
\right),
\\
f_{yz}={}&
\frac{1}{\sqrt{3}}\sin(\pi l)
(\sin\phi_2+\sin\phi_3).
\end{align*}

The form factors entering Eq.~(\ref{eq:supp_Mmp}) are then
\begin{equation}
F(\mathbf{q}) =
\begin{pmatrix}
1+f_A+f_{E,1} & f_{E,2} & f_{xz}\\
f_{E,2} & 1+f_A-f_{E,1} & f_{yz}\\
f_{xz} & f_{yz} & 1+f_A
\end{pmatrix}.
\end{equation}
The factors $F_{\mu\nu}$ multiply the corresponding tensor components in Eq.~(\ref{eq:supp_Mmp}) element by element.

The geometric anisotropy tensor and the phenomenological polarization and momentum form factors constitute an effective Raman vertex. They are not intended as a microscopic calculation of the resonant electronic intermediate states.

\subsubsection{Phonon--magnon Raman response}

The effective Raman operator for simultaneous phonon and magnon creation is
\begin{equation*}
R_{\mu\nu}^{\mathrm{mp},+} =
\sum_{\mathbf{q},\lambda\sigma}
\mathcal{M}_{\mu\nu}^{\lambda\sigma}(\mathbf{q})
b_{\mathbf{q}\lambda}^{\dagger}
a_{-\mathbf{q}\sigma}^{\dagger},
\end{equation*}
where $b_{\mathbf{q}\lambda}^{\dagger}$ and
$a_{\mathbf{q}\sigma}^{\dagger}$ create a phonon
and a magnon, respectively. The two excitations
carry opposite momenta, thereby satisfying momentum
conservation in the Raman scattering process.

Neglecting interactions between the magnon and phonon in the final state, the Stokes scattering intensity is given by
\begin{align*}
I_{\mu\nu}^{\mathrm{mp}}(\Omega)
\propto {}&
\frac{1}{N_q}
\sum_{\mathbf{q},\lambda\sigma}
\left|
\mathcal{M}_{\mu\nu}^{\lambda\sigma}(\mathbf{q})
\right|^2
[1+n_B(\omega_{\mathbf{q}\lambda}^{\mathrm{ph}})]
[1+n_B(\omega_{-\mathbf{q}\sigma}^{\mathrm{m}})]
L_{\Gamma}\left(
\Omega-\omega_{\mathbf{q}\lambda}^{\mathrm{ph}}
-\omega_{-\mathbf{q}\sigma}^{\mathrm{m}}
\right).
\label{eq:supp_Imp}
\end{align*}
The corresponding pair-creation contribution to the imaginary part of the Raman susceptibility is obtained by replacing the product of the Bose factors by
\begin{equation*}
1+n_B(\omega_{\mathbf{q}\lambda}^{\mathrm{ph}})
+n_B(\omega_{-\mathbf{q}\sigma}^{\mathrm{m}}).
\end{equation*}
The Raman response is evaluated throughout the three-dimensional BZ, including all twelve phonon branches and both magnon branches. The calculated spectrum is therefore a matrix-element-weighted joint density of states of the magnon and phonon excitations.

To assess the influence of the altermagnetic magnon splitting, we repeated the phonon–magnon Raman calculation with $J_{10}=J_{11}$, thereby eliminating the exchange-induced splitting while preserving the average longer-range exchange. The resulting spectra are nearly indistinguishable from those obtained with the full magnetic Hamiltonian, demonstrating that the calculated phonon–magnon response is largely insensitive to the altermagnetic splitting.

\subsubsection{Magnetic domain averaging}

To account for the presence of magnetic domains, we consider three equivalent orientations of the N\'eel vector related by rotations of $120^\circ$ about the crystallographic $c$ axis. For each scattering event, the complex Raman tensor $\mathcal{M}$ of the reference domain is transformed according to
\begin{equation*}
\mathcal{M}^{(d)} =
O_d\mathcal{M}O_d^{\mathsf{T}},
\end{equation*}
where
\begin{equation*}
O_d =
\begin{pmatrix}
\cos\theta_d & -\sin\theta_d & 0\\
\sin\theta_d & \cos\theta_d & 0\\
0 & 0 & 1
\end{pmatrix},
\qquad
\theta_d=\frac{2\pi d}{3},
\end{equation*}
with $d=0,1,2$.

For incident and scattered photon polarization vectors $\mathbf{e}_{\mathrm{in}}$ and $\mathbf{e}_{\mathrm{out}}$, respectively, the domain-averaged scattering probability is
\begin{equation*}
\overline{|\mathcal{M}|^2} =
\frac{1}{3}\sum_{d=0}^{2}
\left|
\mathbf{e}_{\mathrm{out}}^{\dagger}
\mathcal{M}^{(d)}
\mathbf{e}_{\mathrm{in}}
\right|^2.
\label{eq:supp_domain}
\end{equation*}
Equal domain populations are assumed. Importantly, the rotation is performed at the level of the complex Raman amplitudes before calculating the scattering intensities. This procedure retains
interference between the different tensor components.

The same domain-averaging procedure is applied to both the two-magnon and phonon--magnon responses. It restores the equivalence of the $XX$ and $YY$ spectra, consistent with measurements performed at the same position on the basal-plane surface.

For circular polarizations, we use the laboratory-frame convention
\begin{equation*}
\mathbf{e}_{R,L} =
\frac{1}{\sqrt{2}}
(\hat{\mathbf{x}}\pm i\hat{\mathbf{y}}).
\end{equation*}
For a symmetric in-plane Raman tensor, averaging
over the three magnetic domains gives the identity
\begin{equation*}
I_{RR}(\Omega)=I_{XX}(\Omega)-I_{XY}(\Omega).
\end{equation*}
In the absence of circular dichroism, one additionally
obtains
\begin{equation*}
I_{RL}(\Omega)=2I_{XY}(\Omega).
\end{equation*}
The calculated phonon--magnon spectral weights, integrated between 35 and 60~meV and normalized to the $XX$ response, are
\begin{equation*}
\begin{split}
I_{XX}:I_{RR}:I_{XY}:I_{RL}
={}&1:0.864:0.136:0.272.
\end{split}
\end{equation*}
The response is thus predominantly in the fully symmetric $A_{1g}$ Raman channel, with a smaller $E_{2g}$ contribution. This is consistent with the experimentally observed similarity between the $RR$ and $XX$ phonon--magnon spectral weights. The symmetry assignment refers to the Raman scattering channel and not to the symmetry of an individual participating phonon.

\subsubsection{Numerical parameters and comparison with experiment}

The phonon--magnon response is calculated on a $24\times24\times24$ momentum mesh at $T=10$~K,
while the two-magnon response is evaluated on a $41\times41\times15$ momentum mesh at $T=15$~K. The difference between these temperatures has little effect on the thermal occupation factors at the characteristic energies of the observed Raman peaks.

Both spectra are evaluated on an energy grid extending from 0 to 120~meV, with an energy spacing of 0.1~meV and a Lorentzian broadening of $\Gamma=1$~meV (half width at half maximum). The magnetic exchange parameters, phonon force constants, and phenomenological phonon--magnon Raman tensors are held fixed during the comparison with experiment.

The calculated Raman intensities are interpolated onto the experimental energy grid. The four experimental spectra in $XX$, $YY$, $ZZ$, and $YZ$ polarizations are fitted simultaneously over the Raman-shift interval 325--700~cm$^{-1}$.

For each polarization $p$, the fitted intensity is written as
\begin{equation*}
I_p^{\mathrm{fit}}(\Omega) =
A_{\mathrm{mp}} I_p^{\mathrm{mp}}(\Omega)
+
A_{\mathrm{2M}} I_p^{\mathrm{2M}}(\Omega;\gamma_1)
+
B_p(\Omega),
\label{eq:supp_fit}
\end{equation*}
where $A_{\mathrm{mp}}$ and $A_{\mathrm{2M}}$ are overall intensity prefactors common to all four polarization configurations. The two-magnon intensity is reconstructed from the exchange resolved Raman amplitudes according to
\begin{align*}
I_p^{\mathrm{2M}}(\Omega;\gamma_1)
={}&
\gamma_1^2 C_p^{11}(\Omega)
+
\gamma_1 C_p^{1r}(\Omega)
+
C_p^{rr}(\Omega),
\end{align*}
where $C_p^{11}$ denotes the contribution from the $J_1$ exchange pathway, $C_p^{1r}$ includes
its interference with all remaining exchange pathways, and $C_p^{rr}$ contains the contributions and mutual interference of the remaining pathways.

The experimental background in each polarization is approximated by a linear function,
\begin{equation*}
B_p(\tilde{\nu}) =
b_{0,p}+b_{1,p}
\tilde{\nu},
\label{eq:supp_background}
\end{equation*}
where $\tilde{\nu}$ denotes the Raman shift in wavenumbers.

The three shared fitting parameters are therefore $A_{\mathrm{mp}}$, $A_{\mathrm{2M}}$, and $\gamma_1$. In addition, two background coefficients are determined independently for each polarization. The intensity prefactors are constrained to be nonnegative, and the exchange Raman coefficient is varied over the interval $0\leq\gamma_1\leq1.5$.

The fitting parameters are obtained by minimizing the unweighted sum of squared residuals,
\begin{equation*}
\mathcal{E} =
\sum_{p,j}
\left[
I_p^{\mathrm{exp}}(\tilde{\nu}_j)
-
I_p^{\mathrm{fit}}(\tilde{\nu}_j)
\right]^2.
\end{equation*}
For each value of $\gamma_1$, the remaining parameters are determined by constrained linear least squares. The optimal value of $\gamma_1$ is then obtained by minimizing the residual over the allowed interval.

The resulting parameters are listed in Table~\ref{tab:supp_fit}. No independent polarization dependent intensity prefactors, additional energy shifts, or adjustments to the calculated spectral linewidths are introduced.

\begin{table}[h]
\centering
\caption{Parameters used in the simultaneous fit of the calculated two-magnon and phonon--magnon spectra to the experimental Raman response. The overall intensity prefactors refer to the numerical normalization of the calculated spectra.}
\label{tab:supp_fit}
\begin{tabular}{lc}
\hline\hline
Parameter & Value \\
\hline
$A_{\mathrm{mp}}$ & 2401.14 \\
$A_{\mathrm{2M}}$ & 5.0034 \\
$\gamma_1$ & 0.7029 \\
$\gamma_2,\gamma_3,\gamma_{10},\gamma_{11}$ & 1 \\
Lorentzian HWHM $\Gamma$ (meV) & 1.0 \\
Phonon--magnon momentum mesh & $24^3$ \\
Two-magnon momentum mesh & $41\times41\times15$ \\
Phonon--magnon temperature (K) & 10 \\
Two-magnon temperature (K) & 15 \\
Number of magnetic domains & 3 \\
Domain populations & $1/3$ \\
Fitting interval (cm$^{-1}$) & 325--700 \\
Root-mean-square residual & 0.9961 \\
\hline\hline
\end{tabular}
\end{table}

\begin{table}[h]
\centering
\caption{Linear background coefficients in experimental intensity units.}
\label{tab:supp_background}
\begin{tabular}{lrr}
\hline\hline
Polarization & $b_{0,p}$ & $b_{1,p}$ \\
\hline
$XX$ & 15.6667  & -0.0119 \\
$YY$ & 12.4660 & -0.0033 \\
$ZZ$ & 8.2831  &  0.0029 \\
$YZ$ & 3.5978  &  0.0041 \\
\hline\hline
\end{tabular}
\end{table}

The optimum value of $\gamma_1\simeq0.70$ indicates that reducing the Raman amplitude associated with the vertical interplane exchange improves the agreement with the experimental polarization dependence. However, owing to destructive interference between different exchange pathways, the fit is not unique. A nearly comparable residual is obtained for $\gamma_1=0$, whereas the conventional Fleury--Loudon choice $\gamma_1=1$ produces a substantially larger residual.

The fitted two-magnon response reproduces the characteristic energy and polarization dependence of the broad magnetic excitation. The calculated phonon--magnon response exhibits a maximum near 47.1~meV, close to the experimental peak at 46.7~meV. However, its calculated full width at half maximum is approximately 13.8~meV, considerably larger than the experimental linewidth of approximately 3~meV.

This discrepancy indicates a limitation of the independent-excitation approximation and/or the phenomenological Raman vertex. Additional momentum selectivity arising from resonant electronic intermediate states or interactions between the magnon and phonon in the final state may be important for understanding the observed line shape.
\end{document}